\documentclass{article}
\usepackage{spconf,amsmath,amsfonts,graphicx,hyperref}
\usepackage{booktabs}
\usepackage{tabularx}
\usepackage{longtable} 
\usepackage{colortbl}
\usepackage{multirow, multicol, array, makecell}
\usepackage{siunitx}
\usepackage{cleveref}
\usepackage{flushend}
\usepackage{orcidlink}
\crefname{section}{Section}{Sections}
\crefname{figure}{Figure}{Figures}
\crefname{table}{Table}{Tables}

\usepackage{glossaries}
\newacronym{cnn}{CNN}{Convolutional Neural Network}
\newacronym{dl}{DL}{Deep Learning}
\newacronym{ai}{AI}{Artificial Intelligence}
\newacronym{dnn}{DNN}{Deep Neural Network}
\newacronym{nn}{NN}{Neural Network}
\newacronym{mmf}{MMF}{Multimedia Forensics}
\newacronym{vc}{VC}{Voice Conversion}
\newacronym{tts}{TTS}{Text-to-Speech}
\newacronym{ann}{ANN}{Artificial Neural Network}
\newacronym{df}{DF}{Deepfake}
\newacronym{ml}{ML}{Machine Learning}
\newacronym{roc}{ROC}{Receiver Operating Characteristic}
\newacronym{auc}{AUC}{Area Under the ROC Curve}
\newacronym{mlp}{MLP}{Multi-Layer Perceptron}
\newacronym{ssl}{SSL}{Self-supervised Learning}
\newacronym{eer}{EER}{Equal Error Rate}
\newacronym{ba}{BA}{Balanced Accuracy}

\newacronym{lda}{LDA}{Linear Discriminant Analysis}
\newacronym{dde}{DD EER}{Data-driven EER}
\newacronym{sse}{SS EER}{Statistical EER}
\newacronym{snr}{SNR}{Signal-to-Noise Ratio}

\title{A GEOMETRIC LENS ON CROSS-CORPUS TRANSFERABILITY \\ FOR SPEECH DEEPFAKE DETECTION}

\name{\parbox{\textwidth}{
\centering
Viola~Negroni \orcidlink{0009-0000-2483-4366}$^*$, 
Mattia~Tamiazzo \orcidlink{0009-0009-1218-5659}$^\dagger$, 
Paolo~Bestagini \orcidlink{0000-0003-0406-0222}$^*$,
Simone~Milani \orcidlink{0000-0001-8266-5839}$^\dagger$,\\
Massimo~Iuliani \orcidlink{0000-0002-5501-4667}$^\ddagger$, 
Marco~Fontani \orcidlink{0000-0002-0630-2128}$^\ddagger$, 
Stefano~Tubaro \orcidlink{0000-0002-1990-9869}$^*$
}
\thanks{This work was carried out through partnership and collaboration with the S\~{a}o Paulo Research Foundation (FAPESP) Horus project, Grant \#2023/12865-8.This manuscript reflects only the authors’ views and opinions, FAPESP cannot be considered responsible for them. All of the authors have reviewed the document and confirm the findings. 
}}
\address{$^*$ Department of Electronics, Information and Bioengineering, Politecnico di Milano - Milano, Italy\\
$^\dagger$ Department of Information Engineering, University of Padova - Padova, Italy \\
$^\ddagger$ Amped Software - Trieste, Italy}

\newcommand{\mt}[1]{{\color{black}#1}}
\newcommand{\sm}[1]{{\color{black}#1}}

\begin{document}
\ninept
\maketitle

\begin{abstract}
\sm{Current speech deepfake detectors built on frozen backbones often do not transfer effectively across corpora, and the geometric factors behind this behavior remain poorly understood.}
We show that a detector's \sm{cross-corpus transferability} can be diagnosed directly from its frozen embedding space, 
\sm{using a Linear Discriminant Analysis (LDA) projection to generate} two interpretable proxies for \sm{the decision boundary}.
\sm{These proxies} closely track detector behavior, providing a low-cost diagnostic of cross-corpus transfer \sm{across six widely used backbones.}
\sm{Direction alignment and transfer gap define} four interpretable regimes, \sm{explaining} why \mt{cross-corpus} pairs transfer well or poorly and why some backbones generalize more consistently than others. 
These regimes remain informative under audio perturbations, showing that the underlying geometry largely persists under distribution shift.
Our results support embedding geometry as a practical, interpretable lens on cross-corpus generalization in speech deepfake detection. 
\end{abstract}


\section{Introduction}
\label{sec:intro}

The rapid progress of speech synthesis technologies has made it increasingly easy to generate highly realistic synthetic speech, raising serious security and privacy concerns across voice-based applications.
To counter this threat, deep learning-based countermeasures \sm{increasingly rely on frozen \gls{ssl} representations paired with a downstream classifier~\cite{wang22_odyssey, salvi2024comparative} and achieve high performance on different datasets.}
However, detectors often fail to generalize across corpora: a countermeasure trained on one dataset can degrade sharply when evaluated on another~\cite{muller2022does}.
While this cross-corpus generalization gap is well documented empirically, \sm{the literature does not explain why some source-target dataset pairs degrade less than others. Indeed,} existing decompositions of the generalization gap operate directly on detection performance~\cite{muller24b_interspeech}, offering little insight into the embedding space itself.

\sm{This work isolates the discriminative structure of latent representations using a linear probing regime, i.e., a linear downstream classifier built on top of an embedding space from a frozen encoder.}
This protocol is well established for representation analysis~\cite{alain2017understanding} and is standard practice in \gls{ssl} benchmarking suites~\cite{yang21c_interspeech}, where a frozen backbone is evaluated through a lightweight, often linear, downstream head.
\sm{The geometric structure of the latent space can be analyzed} with \gls{lda}, \sm{which} gives direct geometric access to the discriminant direction, \sm{instead of} the optimization-derived boundary of a data-driven classifier.

Prior work in speech processing and deepfake detection has used \gls{lda} and other linear discriminants primarily as classifiers or dimensionality-reduction stages within a detection pipeline~\cite{prince2011probabilistic, ji2017ensemble, ahmad2026classical}.
\sm{Unlike previous studies, this paper adopts \gls{lda}} as an analytic probe of the frozen \gls{ssl} model embedding space.
This provides an interpretable account of cross-corpus transfer that a data-driven classifier alone cannot offer.
A separate line of work interprets \gls{ssl} front-ends directly, either in general~\cite{choi2022opening} or specifically for spoofing detection~\cite{xiao2026evidence}.
These works analyze what a representation encodes.
We instead characterize why that encoding might transfer or fail to transfer across corpora.

\sm{We carry out experiments on} six widely employed backbones and show that this geometric lens can (i) decompose transfer into human-interpretable regimes, disentangling a failing source direction from an intrinsically hard target; (ii) offer a geometric account of why some backbones generalize more consistently than others; and (iii) remain diagnostic under realistic signal perturbations.

\section{Method}
\label{sec:method}

Consider a detector trained on one corpus and deployed on another.
When its performance drops, the \gls{eer} alone does not reveal why: the decision rule learned on the training corpus may point in the wrong direction for the new one, or the new corpus may simply be harder to separate, whatever rule is applied.
Telling these two cases apart requires looking inside the embedding space rather than only at the detector's output.
In this section, we show that, in a linear-probing setting, this can be done with a simple closed-form tool, \gls{lda}, whose discriminant direction can be computed on any corpus and compared across corpora.

\vspace{.5em}\noindent\textbf{Problem setting.}
Speech deepfake detection is a binary classification problem: given a speech signal $\mathbf{x}$ with label $y\in\{0,1\}$ ($0$: real, $1$: fake), a detector $\mathcal{D}$ outputs a score $s=\mathcal{D}(\mathbf{x})\in\mathbb{R}$, with higher values indicating that $\mathbf{x}$ is more likely fake, and a decision is taken by thresholding $s$.
In general, $\mathcal{D}$ can be arbitrarily complex.
As motivated in Section~\ref{sec:intro}, we focus on the widely adopted linear-probing setting, in which a frozen \gls{ssl} backbone $f_\theta$ maps $\mathbf{x}$ to a sample-level embedding $\mathbf{e}=f_\theta(\mathbf{x})\in\mathbb{R}^d$, obtained by mean-pooling its frame-level hidden states over time, and a linear head computes $s=\mathbf{w}^\top\mathbf{e}+b$.
This is a simplification of full detectors, which may use non-linear heads or fine-tuned backbones, but it brings a key advantage.
Since the \gls{eer} is obtained by sweeping the threshold over all scores, the bias $b$ plays no role, and a linear detector is fully characterized by its direction $\mathbf{w}$.
Whether a detector transfers then becomes a geometric question: does the direction that separates real from fake speech in one corpus still separate them in another?

\vspace{.5em}\noindent\textbf{Source and target corpora.}
We treat each dataset as a domain.
The \emph{source} domain $A$ is the one whose training partition is used to fit the probe, while the \emph{target} domain $B$ is the one on whose evaluation partition the probe is tested.
To ensure that no information from $B$ enters the probe, all embeddings, including those of $B$, are standardized feature-wise with the per-dimension mean $\mathbf{m}_A$ and standard deviation $\mathbf{s}_A$ computed on $A$'s training partition.
Given a direction $\mathbf{w}$ fitted on $A$ and the $N_B$ standardized evaluation embeddings $\{(\mathbf{e}_i,y_i)\}_{i=1}^{N_B}$ of $B$, we compute the scores
\begin{equation}
z_i=\mathbf{w}^\top\mathbf{e}_i,\qquad i=1,\dots,N_B,
\label{eq:score}
\end{equation}
and obtain $\mathrm{EER}(A,B)$ by sweeping a threshold over $\{z_i\}_{i=1}^{N_B}$ against $\{y_i\}_{i=1}^{N_B}$.
Setting $B=A$ gives the in-domain performance, while $B\neq A$ gives the cross-corpus performance.

\vspace{.5em}\noindent\textbf{Two ways to find the direction.}
The natural way to obtain $\mathbf{w}$ is to train the linear head, as done in practice.
This gives a realistic reference, but the resulting direction is a product of optimization and offers no explicit geometric reading.
We therefore pair it with a statistical alternative that derives the direction in closed form from class statistics.
The two probes share the same linear form and differ only in how the direction is obtained.

\emph{\gls{dde}.}
We train a single-layer perceptron $g_A(\mathbf{e})=\mathrm{softmax}(\mathbf{W}_A\mathbf{e}+\mathbf{b}_A)$, with $\mathbf{W}_A=[\mathbf{w}_{A,0},\mathbf{w}_{A,1}]^\top\in\mathbb{R}^{2\times d}$ and $\mathbf{b}_A\in\mathbb{R}^2$, via gradient descent on the cross-entropy loss.
Its fake-class output is a monotonic function of $(\mathbf{w}_{A,1}-\mathbf{w}_{A,0})^\top\mathbf{e}$; hence it is a linear probe with direction $\mathbf{w}_A^{\mathrm{DD}}=\mathbf{w}_{A,1}-\mathbf{w}_{A,0}$, and using $\mathbf{w}=\mathbf{w}_A^{\mathrm{DD}}$ in \eqref{eq:score} yields $\mathrm{DD\text{-}EER}(A,B)$.
It approximates a real, trained detector and serves as our benchmark.

\emph{\gls{sse}.}
Let $\boldsymbol{\mu}^A_r$ and $\boldsymbol{\mu}^A_f$ be the class-conditional means of the standardized real and fake embeddings of $A$, and $\Sigma_A$ their pooled within-class covariance, estimated from the class-mean-centered residuals of both classes.
As $d$ is large, we regularize $\Sigma_A$ via shrinkage toward a scaled identity~\cite{ledoit2004well}:
\begin{equation}
\Sigma^{\mathrm{reg}}_A=(1-\gamma)\,\Sigma_A+\gamma\,\frac{\mathrm{tr}(\Sigma_A)}{d}\,\mathbf{I}_d,
\label{eq:shrinkage}
\end{equation}
with fixed $\gamma=0.1$.
Assuming Gaussian classes with shared covariance, the Bayes-optimal linear boundary is orthogonal to the Fisher discriminant direction
\begin{equation}
\mathbf{w}_A=\frac{(\Sigma^{\mathrm{reg}}_A)^{-1}(\boldsymbol{\mu}^A_f-\boldsymbol{\mu}^A_r)}{\big\|(\Sigma^{\mathrm{reg}}_A)^{-1}(\boldsymbol{\mu}^A_f-\boldsymbol{\mu}^A_r)\big\|},
\label{eq:fisher}
\end{equation}
and using $\mathbf{w}=\mathbf{w}_A$ in \eqref{eq:score} yields $\mathrm{SS\text{-}EER}(A,B)$.
This is the core of our proposal as this direction has an explicit meaning in the embedding space.
If the two probes rank source--target pairs consistently, as verified in Section~\ref{sec:results}, the statistical direction can stand in for the trained detector, and its explicit form can be used to explain transfer.

\vspace{.5em}\noindent\textbf{From directions to transfer diagnostics.}
We now return to the two causes of poor transfer outlined above.
Because \eqref{eq:fisher} can be computed on any domain, we can also estimate the direction $\mathbf{w}_B$ of the target, using $B$'s embeddings standardized with $A$'s statistics, and compare it with $\mathbf{w}_A$.
Their cosine similarity defines the \emph{direction alignment}
\begin{equation}
\mathrm{align}(A,B)=\mathbf{w}_A^\top\mathbf{w}_B,
\label{eq:align}
\end{equation}
which tells whether the source points the right way for the target.
The \emph{transfer gap}
\begin{equation}
\mathrm{gap}(A\!\to\!B)=\mathrm{SS\text{-}EER}(A,A)-\mathrm{SS\text{-}EER}(A,B)
\label{eq:gap}
\end{equation}
measures how much separability is lost when $A$'s direction is applied to $B$.
Since cross-corpus \gls{eer} typically exceeds in-domain \gls{eer}, the gap is in practice negative or close to zero; we call values near zero (small loss) \emph{high} and strongly negative values (large loss) \emph{low}.
Considered jointly, \eqref{eq:align} and \eqref{eq:gap} separate a misaligned source from an intrinsically hard target, leading to the transfer regimes analyzed in Section~\ref{sec:results}.
\section{Experimental Setup}
\label{setup}
We evaluate our approach across diverse datasets and backbones, detailing the datasets, preprocessing, and model configurations.

\vspace{.5em}\noindent\textbf{Datasets.}
\begin{table}[t]
\centering
\caption{Speech deepfake datasets used in this study.}
\label{tab:datasets}
\footnotesize
\begin{tabular}{llll}
\toprule
Dataset & Attacks & Real source & Train \\
\midrule
ASVspoof 2019~\cite{wang2020asvspoof} & 19 TTS/VC & VCTK & \checkmark \\
ASVspoof 5~\cite{WANG2026101825} & TTS/VC, adv. & MLS & \checkmark \\
SpoofCeleb~\cite{jung2024spoofceleb} & 23 TTS & VoxCeleb1 & \checkmark \\
FakeOrReal~\cite{reimao2019dataset} & 7 TTS & TED/YouTube & \checkmark \\
DiffSSD~\cite{bhagtani2025diffssd} & 10 diff. TTS & LJ/LibriSpeech & \checkmark \\
In-the-Wild~\cite{muller2022does} & Public media & Celebrities & -- \\
MLAAD~\cite{muller2024mlaad} & Multiling. TTS & M-AILABS & -- \\
\bottomrule
\end{tabular}
\end{table}
We consider seven speech deepfake datasets, summarized in Table~\ref{tab:datasets}, spanning diverse generation paradigms (\gls{tts}, voice conversion, diffusion-based synthesis) and real-speech sources.
ASVspoof 2019, ASVspoof 5, SpoofCeleb, FakeOrReal, and DiffSSD provide training, validation, and evaluation partitions, whereas In-the-Wild and MLAAD do not.
We therefore have 5 source and 7 target datasets available for our analyses. 
All samples are tiled to \num{4}-second segments, resampled to \SI{16}{\kilo\hertz}, and amplitude-normalized.
Since dataset sizes vary substantially (e.g., ASVspoof 5 and SpoofCeleb exceed 1M samples each), we subsample all datasets to comparable sizes to avoid size as a confounding factor. 
Training/validation partitions are merged and re-split 90:10 (for FakeOrReal, whose evaluation set was too small, we instead merge evaluation into validation and re-split the original training data). 
Splits are performed at the sample level, stratified by label and generator proportions. 
Consistent speaker-level separation could not be enforced, as speaker metadata is not available for all the considered datasets.
All sets are then subsampled to match the smallest corpus, yielding approximately \num{45000} training, \num{5000} validation, and \num{10000} evaluation samples per dataset, preserving original real/fake and per-generator proportions.

\vspace{.5em}\noindent\textbf{Models.}
\begin{table}
\centering
\caption{Self-supervised backbones used in this study.}
\label{tab:models}
\begin{tabular}{lll}
\toprule
Model & Checkpoint & Params \\
\midrule
w2v-base    & wav2vec2-base~\cite{baevski2020wav2vec}         & 94M  \\
wavlm-base  & wavlm-base~\cite{chen2022wavlm}                 & 94M  \\
hubert-base & hubert-base-ls960~\cite{hsu2021hubert}          & 95M  \\
\midrule
w2v-large   & wav2vec2-large~\cite{baevski2020wav2vec}        & 317M \\
xlsr        & wav2vec2-xls-r-300m~\cite{babu22_interspeech}   & 300M \\
wavlm-large & wavlm-large~\cite{chen2022wavlm}                & 316M \\
\bottomrule
\end{tabular}
\end{table}
We evaluate six self-supervised speech backbones widely adopted in the spoofing and deepfake detection literature~\cite{wang22_odyssey, pascu2024towards, combei24_asvspoof}, spanning two parameter tiers: a $\sim$95M tier and a $\sim$300M tier. 
Within each tier, backbones share comparable capacity but differ in pretraining objective and data, isolating pretraining strategy from raw model size.
\texttt{xlsr} is further distinguished as the only multilingual backbone in our pool. All backbones are used frozen, as motivated in Section~\ref{sec:method}. 
Table~\ref{tab:models} summarizes the checkpoints used.
\section{Results}
\label{sec:results}
We organize our findings along three axes: validating the geometric proxy against the data-driven benchmark, characterizing cross-corpus transfer regimes, and assessing their stability under distribution shift. 
Performance is reported in terms of \gls{eer}, where false acceptance and false rejection rates coincide.

\vspace{0.5em}\noindent\textbf{Geometric Proxy Validation.}
\begin{figure}
    \centering
    \includegraphics[width=0.8\columnwidth]{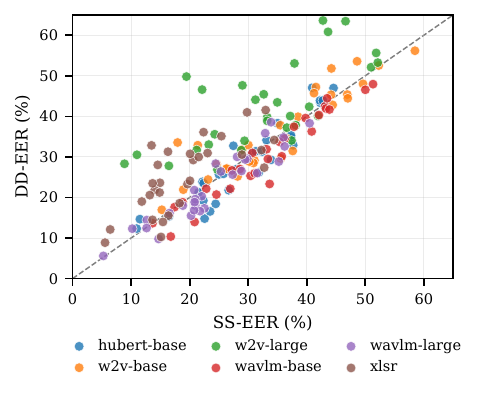}
    \caption{\gls{sse} vs.\ \gls{dde} for all $N=30$ source$\rightarrow$target pairs across six backbones.}
    \label{fig:corr_scatter}
\end{figure}
\begin{table}[t]
\centering
\caption{Correlation between \gls{sse} and \gls{dde}, per backbone.}
\label{tab:correlation}
\begin{tabular}{lccc}
\toprule
Backbone & $N$ & Spearman $\rho$ & $p$-value \\
\midrule
w2v-base    & 30 & $0.871$ & $<0.05$ \\
w2v-large   & 30 & $0.693$ & $<0.05$ \\
xlsr        & 30 & $0.713$ & $<0.05$ \\
wavlm-base  & 30 & $0.962$ & $<0.05$ \\
wavlm-large & 30 & $0.934$ & $<0.05$ \\
hubert-base & 30 & $0.939$ & $<0.05$ \\
\bottomrule
\end{tabular}
\end{table}
For each backbone, we compute \gls{dde} and \gls{sse} across all $N=30$ source$\rightarrow$target pairs (5 trainable source domains, each evaluated against its 6 non-self targets). 
Figure~\ref{fig:corr_scatter} plots \gls{sse} against \gls{dde} for every pair, colored by backbone.
All backbones show a strong, significant positive correlation between the two (Spearman $\rho \in [0.69, 0.96]$, $p<0.05$, Table~\ref{tab:correlation}), confirming that \sm{the ranking among source-target pairs is the same for the} closed-form statistical \gls{lda} proxy \sm{and the} data-driven classifier\footnote{Full \gls{eer} matrices, labelled pairwise diagnostics, and perturbation transition matrices are available at the \href{https://github.com/polimi-ispl/amped-mi-pd}{project repository}.\label{fn:repo}}.

\newcounter{repofn}
\setcounter{repofn}{\value{footnote}}

Notably, standardization is necessary for this result: without it, \texttt{w2v-large} shows a non-significant correlation.
Standardizing features prior to shrinkage restores significance, consistent with all other backbones.
These results validate \gls{sse} as a reliable, low-cost proxy for \gls{dde}, motivating its use as a diagnostic tool in the next section.

\vspace{0.5em}\noindent\textbf{Transfer Regimes.}
\begin{figure*}[t]
\centering
\includegraphics[width=.98\linewidth]{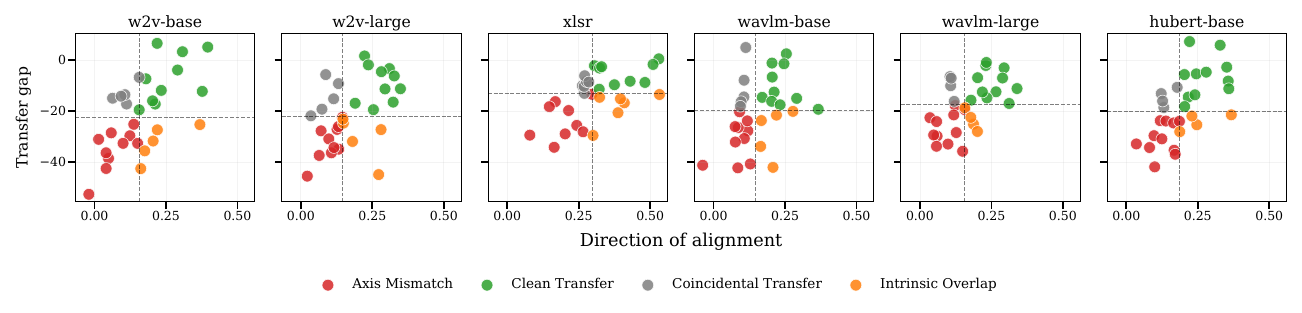}
\vspace{-1.5em}
\caption{Direction alignment vs.\ transfer gap for all $N=30$ source$\rightarrow$target pairs, per backbone. Dashed lines mark the per-backbone median split defining the four regimes.}
\label{fig:regimes}
\end{figure*}
The previous section shows that the \gls{lda} tracks the neural classifier, but a single EER value cannot distinguish two distinct causes of poor transfer: (i) a source direction that fails to generalize, or (ii) a target that is intrinsically hard to separate regardless of direction.
To disentangle these, we decompose each pair along two geometric quantities: direction alignment and transfer gap (see Section~\ref{sec:method}).

A median split on these two quantities yields four regimes: \textit{axis mismatch} (low alignment, low gap), the source direction is wrong for this target; \textit{clean transfer} (high alignment, high gap), the source direction generalizes well; \textit{coincidental transfer} (low alignment, high gap), transfer succeeds despite a dissimilar axis; and \textit{intrinsic overlap} (high alignment, low gap), consistent with the target resisting separation even along an aligned axis.
\mt{Recall that a high gap (close to zero) denotes small transfer loss, while a low gap (strongly negative) denotes large transfer loss (Section~\ref{sec:method}).} 
\sm{The median is a reasonably conventional threshold choice; a fixed, application-motivated cutoff, such as a maximum acceptable \gls{eer} drop, is equally valid.} 
\mt{Note that the four regimes are defined relative to each source domain's own in-domain performance, not by the target's absolute \gls{eer}; a target may be labeled \textit{intrinsic overlap} even with a moderate absolute \gls{eer}, if that value is high relative to how well the source separates itself.}
Figure~\ref{fig:regimes} shows the resulting analysis per backbone.

Individual source$\rightarrow$target pairs reveal consistent domain-level patterns\footnotemark[\arabic{repofn}].
ASVspoof 5 recurs as a strong source, falling in \textit{clean transfer} regardless of target across most backbones.
Averaged over all backbones, it also achieves the lowest mean \gls{eer} of any training domain (\num{27.54}, vs.\ \num{28.65}--\num{34.03} for the others).
FakeOrReal, conversely, recurs as a weak source, falling in \textit{axis mismatch} or \textit{intrinsic overlap} regardless of target.
MLAAD shows the opposite role, resisting transfer as a \emph{target} even when paired with well-aligned sources, consistently absent from \textit{clean transfer} across backbones.

Comparing regimes across backbones also offers a geometric account of why some \gls{ssl} models generalize better than others on average.
\texttt{xlsr} (perhaps the most employed backbone for speech deepfake detection~\cite{tak2022automatic, xiao2025xlsr, zhang2024audio}) visibly shows the highest median direction alignment and median transfer gap of any backbone, shifting its pairs toward the \textit{clean transfer} regime relative to the others.

\vspace{0.5em}\noindent\textbf{Robustness analysis.}
To assess the robustness of the geometric representation under realistic distribution shifts, we perturb the audio signals of the target domain $B$ with several common post-processing operations while keeping the source domain $A$ fixed at its clean condition and therefore its discriminant direction $\mathbf{w}_A$ unchanged.
For each perturbed dataset $B'$, we estimate its own discriminant direction $\mathbf{w}_{B'}$ on the perturbed embeddings and measure $\mathrm{align}(A,B')$ and $\mathrm{gap}(A{\to}B')$.
We consider three perturbation families: lossy compression (MP3, AAC, and Opus at \SIlist{64;32;16}{\kilo\bit\per\second}), additive noise (white, pink, and brown at \SIlist{20;10;5}{\dB} SNR), and bandpass filtering with cutoffs at \SIrange{300}{3400}{\hertz}, \SIrange{500}{3000}{\hertz}, and \SIrange{700}{2800}{\hertz}, with intensity increasing from Low to High (e.g., decreasing bitrate, decreasing SNR, narrowing bandpass cutoffs).

\begin{figure*}
    \centering
    \includegraphics[width=.98\linewidth]{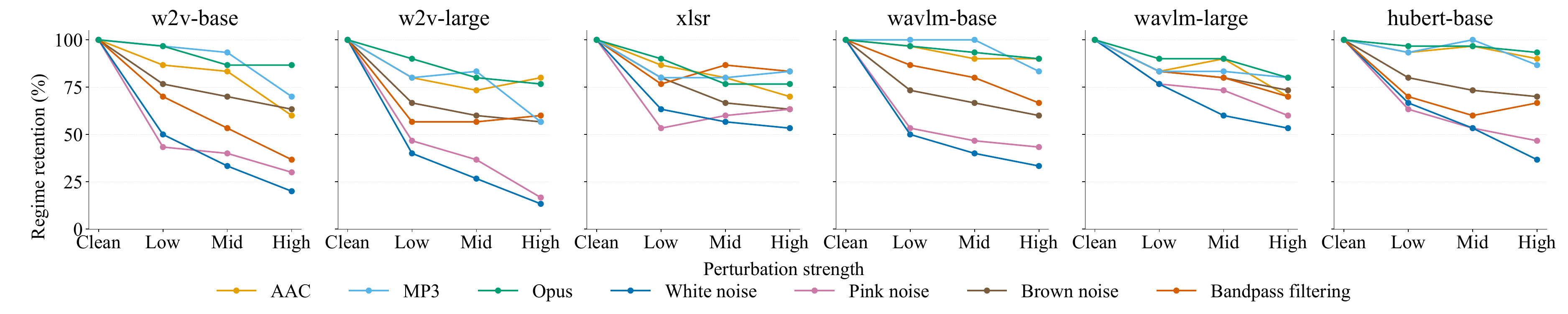}
    \caption{Percentage of dataset pairs retaining their clean-condition regime per backbone, under different perturbation strength.}
    \label{fig:retention}
\end{figure*}

Figure~\ref{fig:retention} reports regime retention, i.e., the fraction of source-target pairs that keep their clean-condition regime (\textit{axis mismatch}, \textit{clean transfer}, \textit{coincidental transfer}, or \textit{intrinsic overlap}), across backbones and perturbations.
Lossy compression has a limited impact on cross-corpus transfer: even using the lowest bitrate value, the transfer gap decreases by only 1--6 \gls{eer} points, with 77--90\% of source--target pairs retaining their clean-data regime.
White and pink additive noise are consistently the most disruptive, decreasing the gap by 10--20 points in \gls{eer} at \SI{5}{\dB} SNR.
The effects of brown noise and bandpass filtering are comparatively mild.

\begin{figure}
    \centering
    \includegraphics[width=0.8\linewidth]{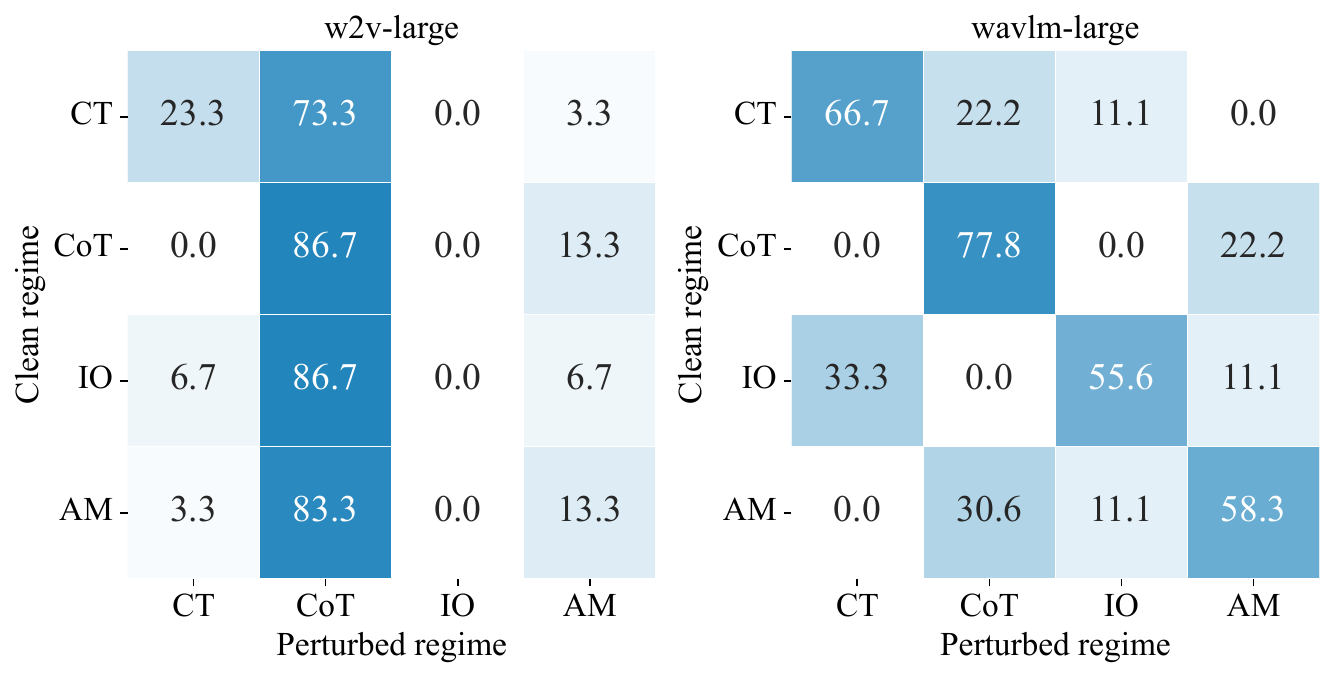}
    \caption{Matrices of regime transitions (\%) for \texttt{w2v-large} and \texttt{wavlm-large} under white noise. CT: Clean Transfer, CoT: Coincidental Transfer, IO: Intrinsic Overlap, AM: Axis Mismatch.}
    \label{fig:transitions}
    \vspace{-1em}
\end{figure}

Robustness seems to depend on the backbone and does not simply follow model size. 
\texttt{w2v-large} is the least robust backbone under white noise, performing worse than its smaller \texttt{w2v-base} counterpart.
\texttt{wavlm-large} and \texttt{xlsr} are consistently the most robust.
Bandpass filtering is particularly backbone-dependent, ranging from near-codec robustness for \texttt{xlsr} and \texttt{wavlm-large} to noise-level degradation for \texttt{w2v-base}.
Figure~\ref{fig:transitions} shows regime transitions for \texttt{w2v-large} and \texttt{wavlm-large}\footnotemark[\arabic{repofn}] under white noise, the condition with the \sm{largest} inter-backbone differences. 
The two models exhibit different transition patterns: \texttt{w2v-large} pairs transition from \textit{clean transfer} to \textit{coincidental transfer}, while \texttt{wavlm-large} retains the clean-transfer regime more frequently.
This suggests that, for \texttt{w2v-large}, white noise primarily disrupts the alignment between source and target discriminant directions, while separability along the target direction is comparatively preserved.

\section{Discussion and Conclusions}
\label{sec:conclusions}
We introduced a geometric lens on cross-corpus transferability for speech deepfake detection, grounded in the closed-form \gls{lda} probe over frozen \gls{ssl} embeddings.
Across six backbones, we showed that this statistical proxy (\gls{sse}) reliably tracks a real, data-driven detector (\gls{dde}), validating it as a low-cost diagnostic.
We further decomposed transfer into direction alignment and transfer gap, yielding four regimes that characterize why a given pair transfers well or poorly and why some backbones generalize more consistently than others.
Finally, we showed that this geometric account remains stable under realistic distribution shifts, with regimes eroding gracefully under lossy compression but degrading more sharply and unevenly across backbones under additive noise, revealing that robustness itself does not simply follow model size.

A central limitation is our focus on the linear-probing regime: both \gls{dde} and \gls{sse} capture only structure that is linearly decodable in a frozen embedding space.
Our results should therefore be viewed as a lower bound on a backbone's potential, not a ceiling; a non-linear probe or full fine-tuning could recover structure invisible to a linear boundary.
Indeed, post-training \gls{ssl} backbones on large-scale genuine/synthetic speech before applying a lightweight linear head already substantially improves generalization~\cite{ge2025post}.
Our geometric lens could thus guide \emph{which} post-training data best improves cross-corpus alignment, a natural future direction.
\mt{Though validated here on audio, the proposed geometric analysis targets the embedding space and the linear probe, not the modality itself, and may be extended to any binary forensic task with a frozen, linearly-probed representation (e.g., image or video forgery detection).}

\bibliographystyle{IEEEbib}
\bibliography{refs}

\end{document}